\ifdefined\XeTeXversion
  \RequirePackage[OT1]{fontenc}
\fi
\documentclass[conference,9pt]{IEEEtran}
\usepackage{cite}
\usepackage{amsmath,amssymb}
\usepackage{graphicx}
\usepackage{array,multirow}
\usepackage[ruled,linesnumbered,noend]{algorithm2e}
\graphicspath{{figs/}}
\newcommand{\circled}[1]{\textcircled{\raisebox{-0.6pt}{\scriptsize #1}}}

\begin{document}

\title{AgenticDTCO: LLM-Guided Design--Technology Co-Optimization with Partial Cell Characterization and In-Loop Instance-Level Vt Assignment}

\author{
\IEEEauthorblockN{Guoyao Cheng$^{1,2}$, Baokang Peng$^{1}$, Lining Zhang$^{1,*}$, and Runsheng Wang$^{2}$}
\IEEEauthorblockA{$^{1}$School of Electronic and Computer Engineering, Peking University, Shenzhen, China\\
$^{2}$School of Integrated Circuits, Peking University, Beijing, China\\
$^{*}$Corresponding author: Lining Zhang (eelnzhang@pku.edu.cn)}
}

\IEEEaftertitletext{\vspace{-0.7\baselineskip}}
\maketitle
\setlength{\abovedisplayskip}{4pt plus 1pt minus 1pt}
\setlength{\belowdisplayskip}{4pt plus 1pt minus 1pt}
\setlength{\belowdisplayshortskip}{3pt plus 1pt minus 1pt}

\begin{abstract}
Design--technology co-optimization (DTCO) improves system power and performance, but each technology setting requires a costly cell-to-system EDA evaluation. Existing searches select candidates and allocate budgets by preset rules and defer threshold voltage ($V_{\mathrm{t}}$) assignment until after the technology search, so they cannot follow the results as they arrive. We therefore present AgenticDTCO, in which a large language model controller decides in every round which candidates to probe, which cell libraries to complete, and which designs to evaluate. It combines partial cell characterization with in-loop instance-level $V_{\mathrm{t}}$ (iVt) assignment. Partial cell characterization corrects the predictions of a candidate before its library is completed, reducing the power and period prediction errors from 1.60\% and 1.14\% to below 0.2\%. In-loop iVt assignment lets variants of evaluated designs compete with new technology settings, so that mixed-$V_{\mathrm{t}}$ results guide candidate selection during the search. On an ASAP7 multiply--accumulate array, AgenticDTCO with 30 system evaluations nearly matches the hypervolume that the same loop with preset rules reaches with 90, with 71.4\% less total time, and exceeds a sequential flow with post-search $V_{\mathrm{t}}$ assignment by 28.2\%.

\end{abstract}


\section{Introduction}
\label{sec:intro}
As the gains from device scaling diminish, design--technology co-optimization (DTCO) has become important for reducing system power and improving performance at advanced nodes~\cite{ren2025orthrus,cheng2026moe,jeong2024mbff,ahn2025ffet}. Technology parameters determine the power and delay of standard cells and in turn affect system power and clock period. Evaluating a new technology setting therefore requires characterizing its complete cell library and analyzing timing and power on the routed design~\cite{choi2024probe3}. One evaluation takes about 1 h of tool time even for a small design, so evaluation cost becomes the main bottleneck of DTCO search.

Prior work lowers the cost of DTCO search with machine-learning library characterization~\cite{klemme2020cell,ma2024gnn,cheng2026pggnn} and surrogate-guided search~\cite{peng2025moil}, such as surrogate-assisted differential evolution (Surrogate DE)~\cite{storn1997de,ren2025orthrus}. However, the system performance of a candidate is known only after complete library characterization and system evaluation. Moreover, these flows select candidates by predicted ranking, and no measurement can correct the predictions before library completion. When several candidates have similar predictions, prediction errors can eliminate promising candidates early.

In addition, the value of a technology setting depends on how threshold voltages ($V_{\mathrm{t}}$) are assigned to cell instances. Instance-level $V_{\mathrm{t}}$ (iVt) assignment lets different instances in a circuit use different $V_{\mathrm{t}}$ to trade speed against power~\cite{sirichotiyakul1999standby,reimann2015gate,wang2022gnneco}. A setting that is not competitive at the default $V_{\mathrm{t}}$ may reach a better power--period tradeoff than the competitive ones under mixed $V_{\mathrm{t}}$. A sequential flow first screens technology settings by their system performance at the default $V_{\mathrm{t}}$ and then applies iVt assignment to the selected settings, so the benefit of mixed $V_{\mathrm{t}}$ cannot affect the screening.

As evaluation results are updated, the candidate regions worth exploring also change. However, existing flows preset the proportions of candidate sources, the characterization quotas, and the evaluation batch sizes~\cite{ren2025orthrus}, so the search cannot adapt. In physical design, large language models (LLMs) have been used to interpret EDA reports and select subsequent optimization directions~\cite{ren2026agenticpd,ghose2026orfsagent,zhou2026cerberus,ouyang2026rsr,tang2026tapco,chhabria2026resizeragent,lin2026pact}, and in device development they generate TCAD decks and compact models~\cite{fan2026agentictcad,su2026llmva}. DTCO search likewise produces continuously updated information, including the prediction errors of candidates, the evaluated power and clock period, and the coverage of the Pareto front. An LLM controller can use this information to reassess the allocation of budgets and the choice of candidates.

\begin{figure*}[t]
\centering
\includegraphics[width=1.0\textwidth]{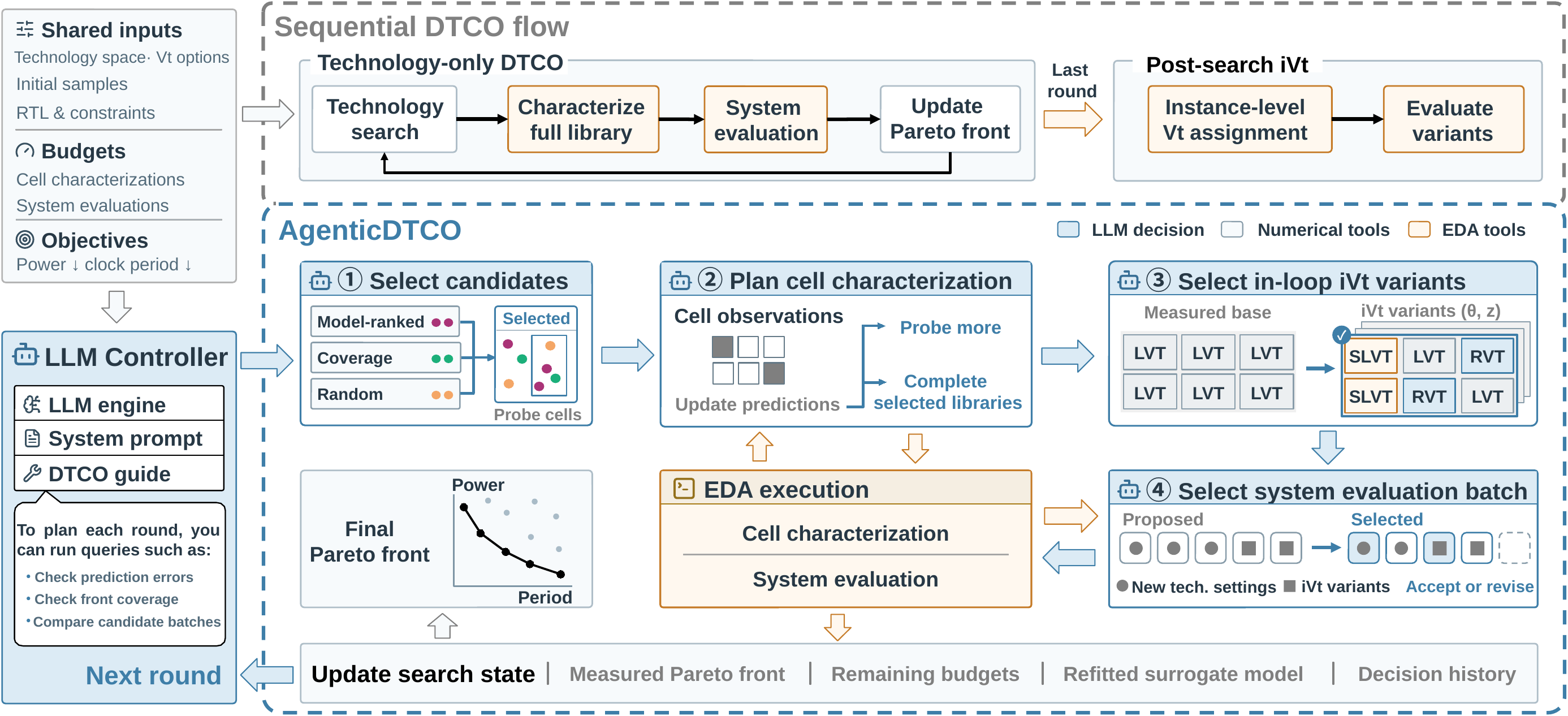}
\caption{Sequential DTCO (top) and AgenticDTCO (bottom) under the same inputs and budgets. The sequential flow completes every library and assigns $V_{\mathrm{t}}$ after the last round. The LLM controller probes candidates before completing libraries and evaluates iVt variants in the loop through decisions \circled{1}--\circled{4}.}
\label{fig:framework}
\end{figure*}

We therefore present AgenticDTCO, an LLM-guided DTCO framework (Fig.~\ref{fig:framework}). Under the two budgets of cell characterization and system evaluation, the LLM controller decides in every round which candidates to probe, which cell libraries to complete, and which designs to evaluate, based on the updated predictions, the current Pareto front, and the remaining budgets. The framework combines partial cell characterization with in-loop iVt assignment. The former corrects the predictions of a candidate with measurements of a few cells before its library is completed, and the latter brings iVt variants of evaluated designs and new technology settings into the same search loop to obtain better power--period tradeoffs.

\begin{figure}[t]
\centering
\includegraphics[width=1.0\linewidth]{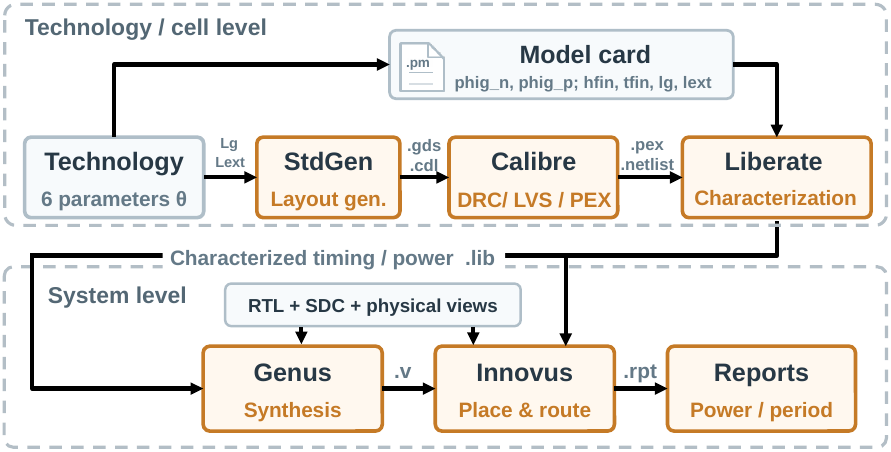}
\caption{Evaluation flow of one DTCO candidate. The system value is known only at the end of the flow.}
\label{fig:chain}
\end{figure}

The main contributions are as follows.
\begin{itemize}
\item \textbf{LLM-Guided Candidate Selection and Budget Allocation:} An LLM controller selects candidates and reallocates the evaluation budgets in every round according to measured results. In the joint search, 42\% of its final Pareto-front points come from candidates with zero initial predicted gain, which a prediction-only screen would eliminate, whereas this share is zero under a fixed policy with preset rules.
\item \textbf{Partial Cell Characterization:} Because cell prediction residuals are correlated, characterizing two of the 26 cells corrects library and system predictions before library completion and reduces the mean absolute percentage error (MAPE) of predicted system power and period from 1.60\% and 1.14\% to below 0.2\%.
\item \textbf{In-Loop iVt Assignment:} iVt assignment is brought into the technology search loop, so that evaluated mixed-$V_{\mathrm{t}}$ results influence the subsequent choice of technology settings. With the same Surrogate DE engine and budget, it raises the hypervolume by 12.6\% over the sequential flow at 90 system evaluations.
\item \textbf{Experimental Validation:} On an ASAP7 multiply--accumulate array, AgenticDTCO with 30 system evaluations nearly matches the hypervolume (HV) of the fixed policy with 90, with 71.4\% less total time, and exceeds the sequential flow by 28.2\%. In technology-only search, it surpasses a single 300-evaluation run of Surrogate DE with 70\% fewer system evaluations.
\end{itemize}

\section{Preliminaries}
\label{sec:prelim}
\subsection{Target Design and Design Space}
\label{sec:space}
We optimize an $8\times8$ systolic array of multiply--accumulate (MAC) units, a common building block in AI accelerators~\cite{jouppi2017tpu}. The evaluation uses the open-source ASAP7 process design kit~\cite{clark2016asap7}, and its default model cards define the nominal technology setting. Table~\ref{tab:1} lists the search variables, their ranges, and their default values.

The design variables are the technology setting $\theta$ and the iVt assignment $z$. The six components of $\theta$ are the NMOS and PMOS gate work functions, fin height, fin thickness, gate length, and source/drain extension length. All six update the model cards. Gate length and extension length also affect cell geometry, and the contact length is adjusted to maintain a constant contacted poly pitch. The array's combinational logic uses 26 standard cells, including drive-strength variants. The sequential cells are not varied with $\theta$ and keep the nominal library in all evaluations. The assignment $z$ selects super-low, low, or regular $V_{\mathrm{t}}$ (SLVT, LVT, or RVT) for each combinational instance. At fixed $\theta$, the three versions of a cell differ only in gate work function and can be exchanged without changing the placement. A technology-only candidate $(\theta,z_0)$ uses LVT throughout. The joint search varies both $\theta$ and $z$.

\ifdefined\tblbox\else\newsavebox{\tblbox}\fi
\begin{table}[t]
\caption{Design space and standard cells}
\label{tab:1}
\centering
\footnotesize
\setlength{\tabcolsep}{2pt}
\renewcommand{\arraystretch}{1.2}
\newcommand{\tblrule}[1]{\noalign{\hrule height #1}}
\newcommand{\tblstack}[1]{{\renewcommand{\arraystretch}{1}%
\begin{tabular}[c]{@{}c@{}}\rule{0pt}{1.2\ht\strutbox}#1\rule[-1.2\dp\strutbox]{0pt}{0pt}\end{tabular}}}
\newcommand{\tblhead}[1]{{\bfseries\boldmath\tblstack{#1}}}
\begin{lrbox}{\tblbox}%
\begin{tabular}{@{}c|c|c@{}}
\tblrule{0.8pt}
\tblhead{Category} & \tblhead{Parameter / Component} & \tblhead{Range (default)} \\
\tblrule{0.6pt}
\multirow{6}{*}{Technology}
& NMOS work function \texttt{phig\_n} (eV) & 4.302--4.312 (4.307) \\
& PMOS work function \texttt{phig\_p} (eV) & 4.863--4.873 (4.868) \\
& Fin height \texttt{hfin} (nm) & 28--36 (32) \\
& Fin thickness \texttt{tfin} (nm) & 5.8--7.2 (6.5) \\
& Gate length \texttt{lg} (nm) & 17--23 (20) \\
& S/D extension \texttt{lext} (nm) & 4--6 (5) \\
\hline
Vt options & \tblstack{Instance-level threshold voltage\\(iVt) assignment} & SLVT, LVT, RVT (LVT) \\
\hline
\tblstack{Standard\\cells} &
\multicolumn{2}{c@{}}{\tblstack{26 ASAP7 6-track cells:\\
AND2~$\times$2/4, AND3, NAND2~$\times$1/2, NAND3, AOI21,\\
OR2~$\times$2/4, OR3, NOR2, XOR2, XNOR2, MAJ~$\times$1/2,\\
INV~$\times$1/2/4/8, BUF~$\times$2/4/8, AO21/22, OA21/22}} \\
\tblrule{0.8pt}
\end{tabular}%
\end{lrbox}%
\ifdim\wd\tblbox>\linewidth
\resizebox{\linewidth}{!}{\usebox{\tblbox}}%
\else
\usebox{\tblbox}%
\fi
\end{table}

\subsection{Automated EDA Evaluation Flow}
\label{sec:chain}
Fig.~\ref{fig:chain} shows how a technology setting is evaluated. At the cell level, StdGen generates the cell layouts from the geometry parameters~\cite{guo2025multirow}, Calibre runs design-rule and layout-versus-schematic checks and extracts parasitics, and Liberate characterizes the extracted netlists with the updated model cards to produce timing and power libraries. At the system level, Genus synthesizes the design and Innovus places and routes it with each candidate library. Each system evaluation extracts parasitics and analyzes timing and power under a 700-ps clock constraint. The clock period $T$ is this constraint minus the worst setup slack, and the total power $P$ is reported at the same constraint with the tool's default switching activity. For an iVt variant, the flow reuses the routed checkpoint of its base design and characterizes only the missing cell versions. An engineering change order (ECO) in Innovus swaps the selected instances, and extraction and timing and power analysis are repeated.

\subsection{Budgeted Search Problem}
\label{sec:problem}
A design $(\theta,z)$ has system power $P$ and clock period $T$, both to be minimized. The search maximizes the hypervolume~\cite{zitzler1999spea} of the Pareto front $\mathcal{F}$ of the evaluated designs, subject to the characterization and system evaluation budgets
\begin{equation}
\max\ \operatorname{HV}(\mathcal{F}) \quad \text{s.t.}\quad
n_c\le B_c,\quad n_s\le B_s.
\label{eq:problem}
\end{equation}
Here $n_c$ and $n_s$ count cell characterizations and system evaluations, and $B_c$ and $B_s$ are the corresponding budgets. Characterizing one cell of one library, from layout generation to Liberate, costs one unit of $B_c$. A probe of $k$ cells therefore costs $k$ units, completing that library costs the remaining $26-k$, and an iVt variant costs the cell versions that it still lacks. Each evaluated design, a new technology setting or an iVt variant, costs one unit of $B_s$. We normalize $P$ and $T$ by their values at the nominal technology setting with all instances at LVT and use $(1,1)$ as the HV reference point.

\section{Methodology}\label{sec:method}
AgenticDTCO divides each round among three roles, as shown in Fig.~\ref{fig:framework} and Algorithm~\ref{alg:loop}. Numerical tools propose and score options with surrogate models. The LLM controller chooses among them. EDA tools run the chosen characterizations and system evaluations.

\begin{algorithm}[t]
\footnotesize
\caption{AgenticDTCO Search Loop}
\label{alg:loop}
\DontPrintSemicolon
\SetCommentSty{textnormal}
\SetKwInOut{ADInput}{Input}
\SetKwInOut{ADOutput}{Output}
\SetKwFunction{ADFit}{Fit}
\SetKwFunction{ADFront}{Front}
\SetKwFunction{ADPool}{Pool}
\SetKwFunction{ADProbe}{Probe}
\SetKwFunction{ADCondition}{Condition}
\SetKwFunction{ADCharacterize}{Characterize}
\SetKwFunction{ADVariants}{Variants}
\SetKwFunction{ADBatches}{Batches}
\SetKwFunction{ADEvaluate}{Evaluate}
\SetKw{ADBreak}{break}
\providecommand{\ADstep}[1]{\textcircled{\scriptsize #1}}
\ADInput{design space $\Theta$, initial samples $\mathcal D_0$,
budgets $(B_c,B_s)$, rounds $R$,
policy $\pi$ (LLM controller or fixed policy)}
\ADOutput{EDA-evaluated Pareto front $\mathcal F$}
$(\mathcal D,\mathcal L)\gets\mathcal D_0$;
$(M,\Sigma)\gets\ADFit{$\mathcal L,\mathcal D$}$;
$\mathcal F\gets\ADFront{$\mathcal D$}$\;
\tcp{$\Omega$: front, history, budgets; $S_t$: round-$t$ probe set, Eq.~(\ref{eq:variance})}
$(b_c,b_s)\gets(B_c,B_s)$ \tcp*[r]{Checked before each action}
\For{$t\gets 1$ \KwTo $R$}{
\lIf{$b_s=0$}{\ADBreak}
$C\gets\pi_1(\ADPool{$\Theta,M,\mathcal F$},\Omega)$
\tcp*[r]{\ADstep{1} Select candidates}
$\ell_S\gets\ADProbe{$C,S_t;\mathcal L,b_c$}$ \tcp*[r]{Characterize probe cells}
$\widehat M\gets\ADCondition{$M,\Sigma,\ell_S$}$ \tcp*[r]{Eq.~(\ref{eq:condition})}
$Q\gets\pi_2^{\mathrm{probe}}(C,\widehat M,\Omega)$
\tcp*[r]{\ADstep{2} Plan cell characterization}
\If{$Q\ne\emptyset$}{
$\ell_S\gets\ell_S\cup\ADProbe{$Q;\mathcal L,b_c$}$;
$\widehat M\gets\ADCondition{$M,\Sigma,\ell_S$}$\;
}
$H\gets\pi_2^{\mathrm{complete}}(C,\widehat M,\Omega)$\;
$C^+\gets\ADCharacterize{$H;\mathcal L,b_c$}$ \tcp*[r]{Complete libraries}
$\widehat M\gets\ADCondition{$M,\Sigma,\mathcal L|_C$}$ \tcp*[r]{Refresh predictions}
$U\gets\pi_3(\ADVariants{$\mathcal D$},\Omega)$
\tcp*[r]{\ADstep{3} Select in-loop iVt variants}
$W\gets\ADCharacterize{$U;\mathcal L,b_c$}$
\tcp*[r]{Cell versions (\S\ref{sec:ivt})}
$E\gets\ADBatches{$C^+\cup W,\widehat M,\Omega$}$ \tcp*[r]{Score candidate batches}
$X\gets\pi_4(E,\Omega)$
\tcp*[r]{\ADstep{4} Select system evaluation batch}
\If{$X\ne\emptyset$}{
$\mathcal D\gets\mathcal D\cup\ADEvaluate{$X;b_s$}$ \tcp*[r]{Keep valid $(P,T)$}
$\mathcal F\gets\ADFront{$\mathcal D$}$\;
}
$(M,\Sigma)\gets\ADFit{$\mathcal L,\mathcal D$}$
\tcp*[r]{Refit for next round}
}
\Return{$\mathcal F$}\;
\end{algorithm}

\subsection{LLM-Controlled Search Loop}\label{sec:loop}
The search fits the surrogate models and constructs the initial Pareto front from the EDA results of the initial samples $\mathcal{D}_0$. Each round then proceeds through the four decisions in Fig.~\ref{fig:framework}.

\noindent\textbf{1) Select candidates.} Numerical tools generate a candidate pool that mixes three sources: candidates ranked by predicted HV gain, candidates that cover unexplored regions of the design space, and random samples. The controller chooses which candidates to probe and thereby the share of each source. The \emph{probe cells} of each chosen candidate, a small subset of its library, are then characterized.

\noindent\textbf{2) Plan cell characterization.} The probes update the predictions of each candidate. The controller then chooses which candidates receive additional probe cells and which libraries are completed.

\noindent\textbf{3) Select in-loop iVt variants.} Numerical tools generate mixed-$V_{\mathrm{t}}$ variants of evaluated base designs that lie on the front of default-$V_{\mathrm{t}}$ designs. The controller selects variants and schedules characterization of the cell versions they still require.

\noindent\textbf{4) Select the system evaluation batch.} New technology settings and iVt variants with the required libraries are eligible for system evaluation. Numerical tools score candidate batches by their expected HV gain~\cite{emmerich2006single} over the current Pareto front, using the same sampled predictions for all batches. The controller accepts the highest-scoring batch or revises its composition and size.

The controller is an LLM that calls tools. Its context holds a system prompt with the objective and the two budgets, and a \emph{DTCO guide}, a short text that defines the decision procedure of each round: what each stage may decide, which evidence it reads, and which fields it outputs. At each decision, it receives the options scored by the numerical tools together with the current front, the remaining budgets, and its earlier decisions and their outcomes. It can query three further tools: the history of prediction errors, the coverage of the front, and the predicted gain of an alternative batch. It returns a structured action, which a checker validates against the option list and the remaining budgets before execution. If an action is invalid, the checker returns the reason and the controller issues the action again, at most twice per decision. The fixed-policy baseline in Section~\ref{sec:results} keeps the loop, the numerical tools, and the checker, and replaces the controller's four decisions with preset rules.

\subsection{Partial Cell Characterization and Prediction Update}\label{sec:probe}
\begin{figure}[t]
\centering
\includegraphics[width=1.0\linewidth]{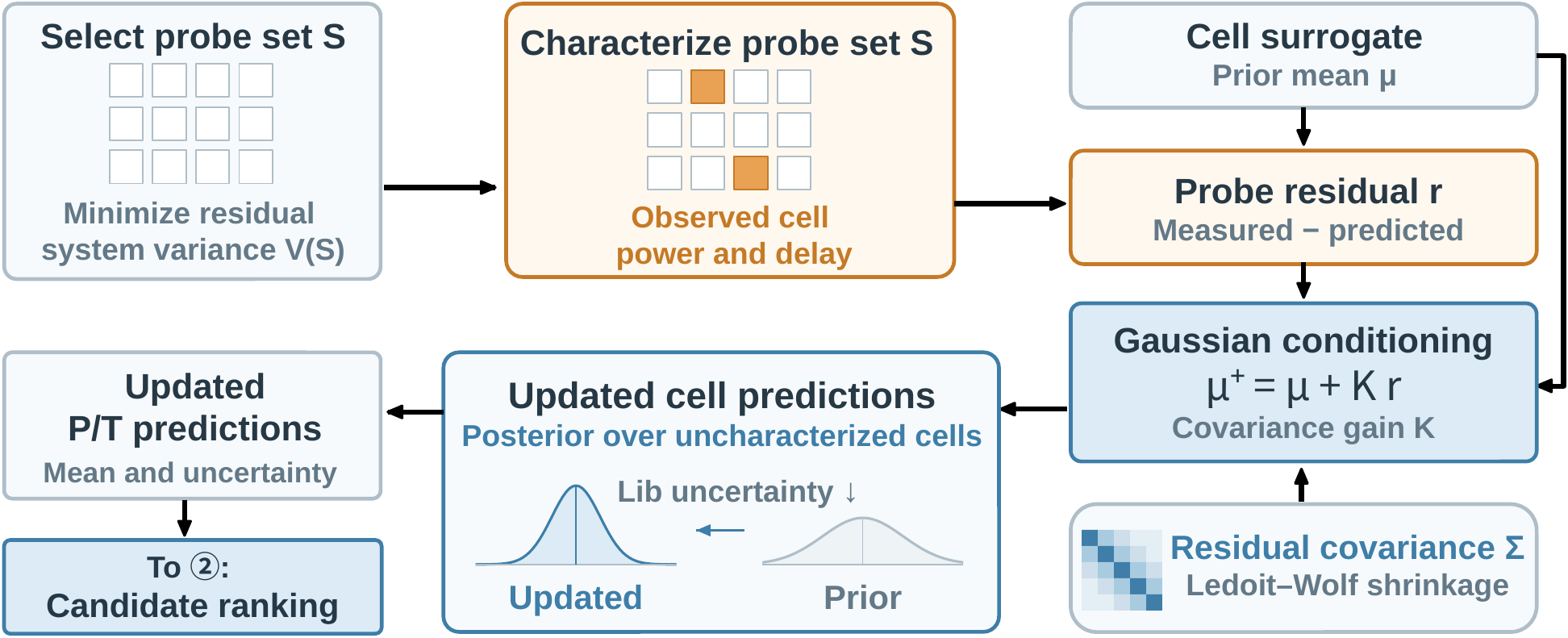}
\caption{Partial cell characterization and prediction update. Characterizing only the probe set $S$ corrects the predictions of the uncharacterized cells and of the system before the library is complete.}
\label{fig:probe}
\end{figure}

Standard cells at one technology setting are built from the same transistors, so the errors of their predicted power and delay are correlated. Across the libraries of the 64 initial samples, the mean pairwise correlation of the cell residuals is 0.91 for power and 0.98 for delay. Measuring a few cells therefore reveals most of the error of the others. As shown in Fig.~\ref{fig:probe}, we use measurements from the probe cells to update predictions for the remaining cells and propagate the updates to system power and clock period before library completion.

An Extra-Trees surrogate~\cite{geurts2006extratrees} maps $\theta$ to estimates of the cell feature vector $\ell$, which contains the log ratios of cell power and delay to their nominal-library values. The prior mean is $\mu=f_c(\theta)+\beta$, where $f_c(\theta)$ is the surrogate prediction and $\beta$ is the mean held-out residual on the initial samples. We estimate the residual covariance $\Sigma$ from the same residuals using Ledoit--Wolf shrinkage~\cite{ledoit2004shrinkage}. A system surrogate predicts $P$ and $T$, each with a ridge-regression trend and a Gaussian-process residual, from $\theta$ and two weighted averages of cell power and delay ratios. The weights are each cell type's share of total power and of near-critical path delay in the nominal design.

We select probe cells according to their effect on system prediction~\cite{chaloner1995bayesian}. Let $S$ index the power and delay coordinates of the selected cells. Let $G$ denote the local sensitivity of normalized system outputs to $\ell$, and let $J$ be the mean of $G^\mathsf{T}G$ over the candidates chosen in decision~1 of the current round. For a given number of probes, we choose $S$ to minimize the residual linearized variance
\begin{equation}
V(S)=\operatorname{tr}\!\left[J\left(\Sigma-\Sigma_{\cdot S}\Sigma_{SS}^{-1}\Sigma_{S\cdot}\right)\right].
\label{eq:variance}
\end{equation}
The probe set is chosen again in every round with the refitted models and is shared by all candidates of that round. Given the characterized probe values $\ell_S$, Gaussian conditioning yields
\begin{equation}
\mu^{+}=\mu+Kr,\quad K=\Sigma_{\cdot S}\Sigma_{SS}^{-1},\quad r=\ell_S-\mu_S.
\label{eq:condition}
\end{equation}
The updated covariance is $\Sigma^{+}=\Sigma-K\Sigma_{S\cdot}$. We convert the updated features to the inputs of the system surrogate to revise the estimates of $P$ and $T$. Posterior samples estimate the uncertainty propagated from cell predictions to these outputs. The updated predictions guide decision~2. Library completion reuses the characterized probe cells.

\ifdefined\tblbox\else\newsavebox{\tblbox}\fi

\begin{table}[t]
\caption{Hypervolume and evaluation cost by search budget}
\label{tab:2}
\centering
\footnotesize
\setlength{\tabcolsep}{2pt}
\renewcommand{\arraystretch}{1.2}

\newcommand{\tblrule}[1]{\noalign{\hrule height #1}}
\newcommand{\tblstack}[1]{{\renewcommand{\arraystretch}{1}%
  \begin{tabular}[c]{@{}c@{}}
    \rule{0pt}{1.2\ht\strutbox}#1\rule[-1.2\dp\strutbox]{0pt}{0pt}
  \end{tabular}}}
\newcommand{\tblhead}[1]{{\bfseries\boldmath\tblstack{#1}}}

\begin{lrbox}{\tblbox}%
\begin{tabular}{@{}c|ccccc@{}}
\tblrule{0.8pt}
\multicolumn{1}{@{}c}{\tblhead{Search}} &
\tblhead{Method} &
\tblhead{System\\evals.} &
\tblhead{Cell\\characterizations} &
\tblhead{Total\\time (h)} &
\tblhead{HV ($\times 10^{-3}$)\\mean $\pm$ std} \\
\tblrule{0.6pt}

\multirow{7}{*}{\tblhead{Technology-\\only}}
& AgenticDTCO  & 30  & \textbf{1186} & \textbf{29.97}  & {\boldmath$5.124 \pm 0.088$} \\
& Fixed policy & 30  & 1408          & 34.09          & $4.728 \pm 0.113$ \\
& Surrogate DE & 30  & 1560          & 35.99          & $4.557 \pm 0.244$ \\
\cline{2-6}
& AgenticDTCO  & 90  & \textbf{3901} & \textbf{100.19} & {\boldmath$5.578 \pm 0.063$} \\
& Fixed policy & 90  & 4027          & 100.62         & $5.196 \pm 0.225$ \\
& Surrogate DE & 90  & 4680          & 107.98         & $5.034 \pm 0.088$ \\
\cline{2-6}
& Surrogate DE & 300 & 15600         & 359.93         & 5.360 (1 seed) \\
\tblrule{0.6pt}

\multirow{7}{*}{\tblhead{Joint\\(with iVt)}}
& AgenticDTCO (in-loop iVt)              & 30 & 1437          & \textbf{26.18} & {\boldmath$8.866 \pm 0.158$} \\
& Fixed policy (in-loop iVt)             & 30 & 1536          & 31.62          & $6.755 \pm 0.307$ \\
& Sequential flow (Surrogate DE)          & 30 & \textbf{1352} & 30.32          & $6.918 \pm 0.354$ \\
\cline{2-6}
& AgenticDTCO (in-loop iVt)              & 90 & 4647          & \textbf{86.19} & {\boldmath$9.461 \pm 0.049$} \\
& Fixed policy (in-loop iVt)             & 90 & 4481          & 91.65          & $8.881 \pm 0.236$ \\
& Surrogate DE (in-loop iVt) & 90 & 4641          & 92.41          & $8.355 \pm 0.023$ \\
& Sequential flow (Surrogate DE)          & 90 & \textbf{4433} & 102.11         & $7.421 \pm 0.264$ \\
\tblrule{0.8pt}
\end{tabular}%
\end{lrbox}%

\ifdim\wd\tblbox>\linewidth
  \resizebox{\linewidth}{!}{\usebox{\tblbox}}%
\else
  \usebox{\tblbox}%
\fi

\par\smallskip
\end{table}

\subsection{In-Loop Instance-Level $V_{\mathrm{t}}$ Assignment}\label{sec:ivt}
An iVt variant is much cheaper to evaluate than a new technology setting. It keeps the technology setting $\theta$ of an evaluated base design $(\theta,z_0)$, so it reuses the routed checkpoint of that design and needs only the SLVT and RVT versions of the cells it swaps. AgenticDTCO therefore builds variants during the search and lets them compete with new settings. A timing-based rule first assigns SLVT, LVT, or RVT to each instance. From the base design's post-route timing report, let $d_i$ be the longest reported path delay through instance $i$ and let $D=\max_i d_i$. For a target period ratio $\kappa$, the rule assigns SLVT to instances with $d_i>\kappa D$. Of the remaining instances, those satisfying $\rho d_i\leq\kappa D$ receive RVT and the rest retain LVT, where $\rho$ is the RVT-to-LVT delay ratio. We use $\kappa D$ as a period estimate for ranking. EDA analysis after cell substitution determines the actual clock period.

The estimated variant power combines the total base power $P_b$ with a correction for the cell substitutions,
\begin{equation}
\widehat P=P_b+\sum_f\tau_f\sum_{i\in I_f}p_i\left(\eta_{f,c(i)}-1\right).
\label{eq:power}
\end{equation}
Here $f$ denotes SLVT or RVT, $I_f$ is the set of instances assigned to $f$, and $p_i$ is the internal power of instance $i$ in the base report. For cell type $c(i)$, $\eta_{f,c(i)}$ is the power ratio of version $f$ to LVT, taken from cells measured earlier in the same run where available and otherwise from a prior ratio. The prior ratios and the power correction coefficients $\tau_{\mathrm{SLVT}}=0.6$ and $\tau_{\mathrm{RVT}}=0.8$ are fixed values from a one-time calibration on base designs outside the reported runs. Leakage stays below 0.28\% of total power in the default-$V_{\mathrm{t}}$ designs and iVt variants examined in this work, so the estimate neglects it. Numerical tools rank variants by predicted HV gain for decision~3.

Once the required cells are characterized, variants compete with new technology settings for system evaluations in decision~4, and an ECO swaps the cells of each selected variant in place. The measured variants join the Pareto front. The expected HV gain of each new setting is then computed against a front that already contains mixed-$V_{\mathrm{t}}$ designs, so iVt results steer the choice of new settings. New default-$V_{\mathrm{t}}$ designs can serve as bases for later variants.

\section{Experimental Results and Discussion}\label{sec:results}

\subsection{Experimental Setup}\label{sec:setup}
The experiments use the ASAP7 $8\times 8$ MAC array and the EDA flow in Fig.~\ref{fig:chain}. We characterize cells at the typical--typical corner, 0.7~V, and $25\,^\circ$C, using Liberate~19.2, Calibre~2019.3, Genus~19.12, and Innovus~20.10. All methods start from the same 64 Sobol samples~\cite{sobol1967distribution}, which train the cell-library and system surrogate models. After initialization, we consider two budgets: 30 system evaluations and 1560 cell characterizations over five rounds, and 90 system evaluations and 4680 cell characterizations over 15 rounds. Both correspond to an average of six system evaluations and 12 complete 26-cell libraries per round. Each selected candidate is first probed with the two cells that minimize~(\ref{eq:variance}) over all cell pairs, and a candidate chosen for additional probes receives two more. A two-cell probe thus costs one thirteenth of a complete library. The iVt variants are generated with $\kappa\in\{0.985, 0.97, 0.955, 0.94\}$ and $\rho=1.19$. Total time is the wall-clock time after initialization on an Intel Xeon Gold 5218R server and covers all EDA steps and the LLM time. AgenticDTCO uses \texttt{gpt-6.1-sol} with high reasoning effort unless otherwise stated. We report the mean and standard deviation of HV over three seeds in units of \(10^{-3}\). The seed changes the random draws in candidate generation and prediction sampling.

\begin{figure}[t]
\centering
\includegraphics[width=0.75\linewidth]{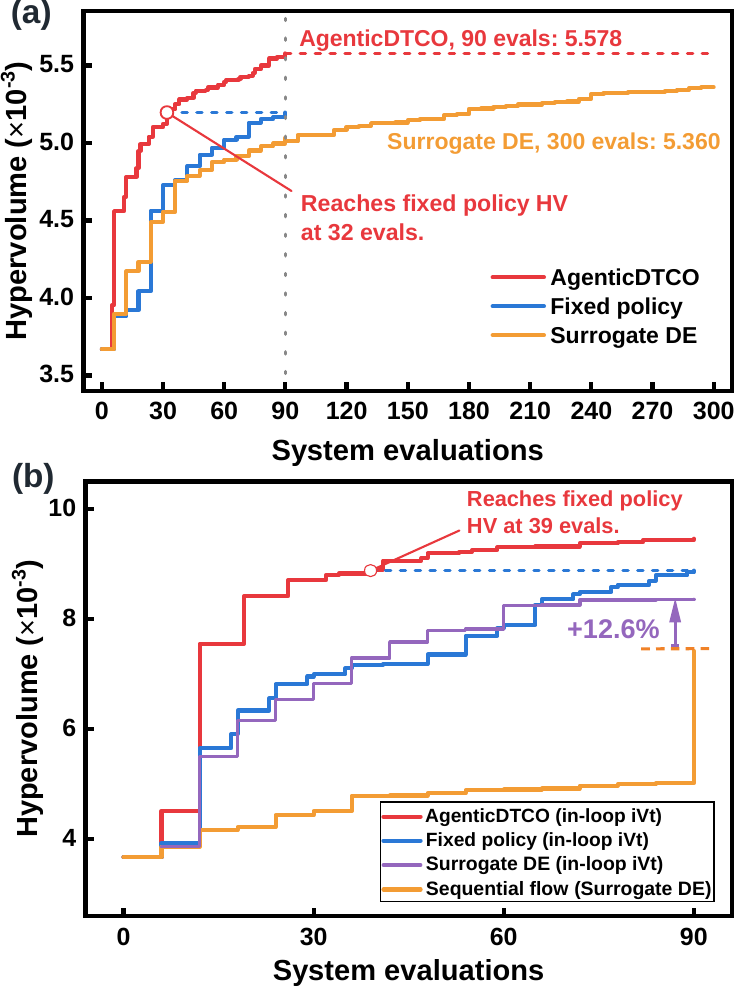}
\caption{Mean HV against system evaluations in the 90-evaluation runs. Circles mark where AgenticDTCO reaches the final HV of the fixed policy. (a) Technology-only search. (b) Joint search.}
\label{fig:main}
\end{figure}

Like the automated scripted flows in~\cite{lin2026pact,ren2025orthrus,peng2025moil}, the fixed policy isolates the controller. It shares the candidate pool, surrogate models, batch scoring, action checks, and budgets with AgenticDTCO and replaces only the four decisions with preset rules. Each round, it selects 28 model-ranked, six coverage, and six random candidates from a pool of 200 and probes each with two cells. After the predictions are updated, it gives the nine candidates with the highest predicted HV gain two more probe cells, updates the predictions again, and completes the libraries of the top eight. In the joint search, it selects four technology bases and adds the two iVt variants with the highest predicted HV gain in each round, and it evaluates the six-design batch with the highest expected HV gain. The candidate, probe, and completion counts follow the average allocation of the LLM controller in preliminary runs.

For technology-only search, we use Surrogate DE~\cite{storn1997de,ren2025orthrus} as a conventional DTCO baseline. Each round, it completes the libraries of the 12 candidates with the highest predicted HV gain, reranks them, and evaluates the top six. The sequential flow first runs Surrogate DE at the default $V_{\mathrm{t}}$ to optimize the technology parameters. After the technology is fixed, it spends its last six system evaluations on the six highest-ranked iVt variants from its Pareto front. Surrogate DE with in-loop iVt evaluates four new settings and two variants of one front base in each round from round~2.

\begin{figure}[t]
\centering
\includegraphics[width=1.0\linewidth]{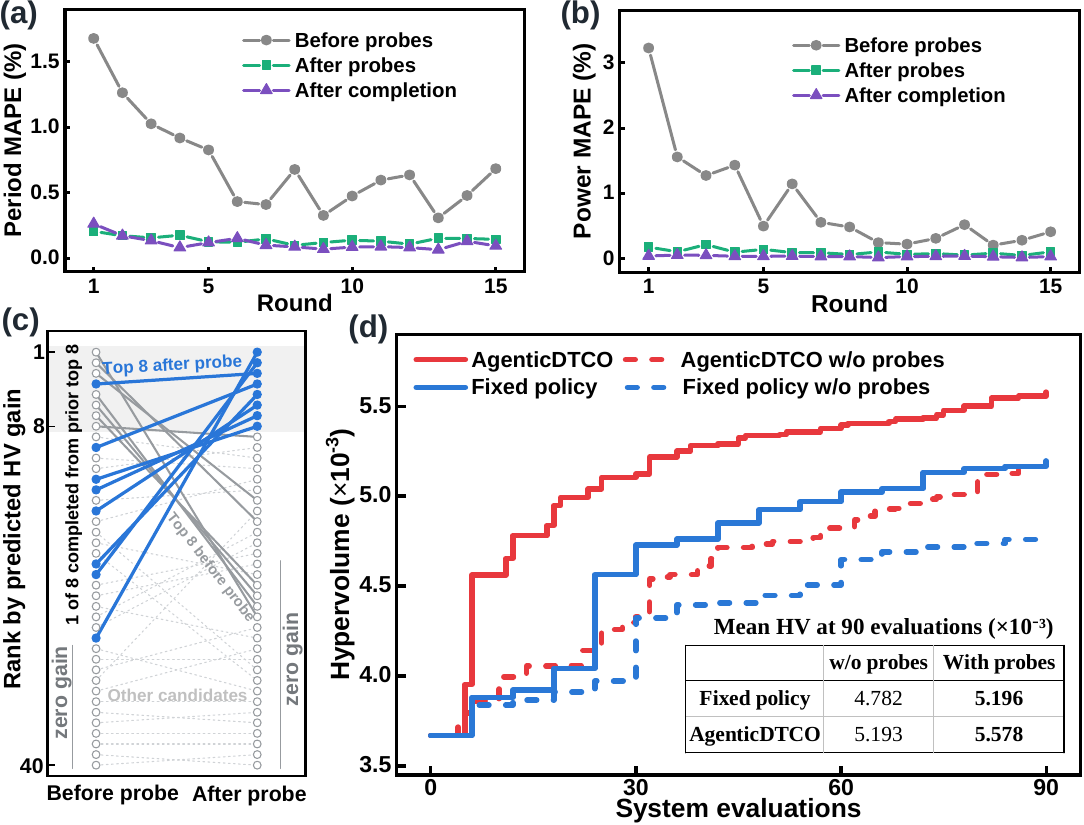}
\caption{Effect of partial cell characterization. (a) Period and (b) power MAPE of the system prediction per round. (c) Ranks of the 40 candidates probed in round~1 of a fixed-policy run. (d) HV in the technology-only search with and without probes. Two probe cells bring the error close to that of a complete library and reorder the candidates.}
\label{fig:mech}
\end{figure}

\subsection{Search Efficiency under Evaluation Budgets}\label{sec:quality}
As shown in Fig.~\ref{fig:main} and Table~\ref{tab:2}, AgenticDTCO achieves higher mean HV than the fixed policy at both budgets in both search spaces, with less total time. The budgets in the table are run separately, so the 30-evaluation rows of Table~\ref{tab:2} are not points on the 90-evaluation curves of Fig.~\ref{fig:main}. In the technology-only search, it exceeds the fixed policy by 8.4\% at 30 system evaluations and by 7.4\% at 90. With 90 evaluations, it reaches a mean HV of 5.578, 4.1\% above the 5.360 that the conventional Surrogate DE reaches with 300, while using 70.0\% fewer system evaluations and 75.0\% fewer cell characterizations.

In the joint search, AgenticDTCO exceeds the fixed policy in mean HV by 31.3\% at 30 system evaluations and by 6.5\% at 90, with 17.2\% and 6.0\% less total time, respectively. With a 30-evaluation budget, it reaches 8.866 and nearly matches the 8.881 that the fixed policy reaches with 90, while using 67.9\% fewer cell characterizations and reducing the mean total time by 71.4\%, from 91.65 to 26.18~h.

\suppressfloats[t]
\begin{figure}[t]
\centering
\includegraphics[width=0.81\linewidth]{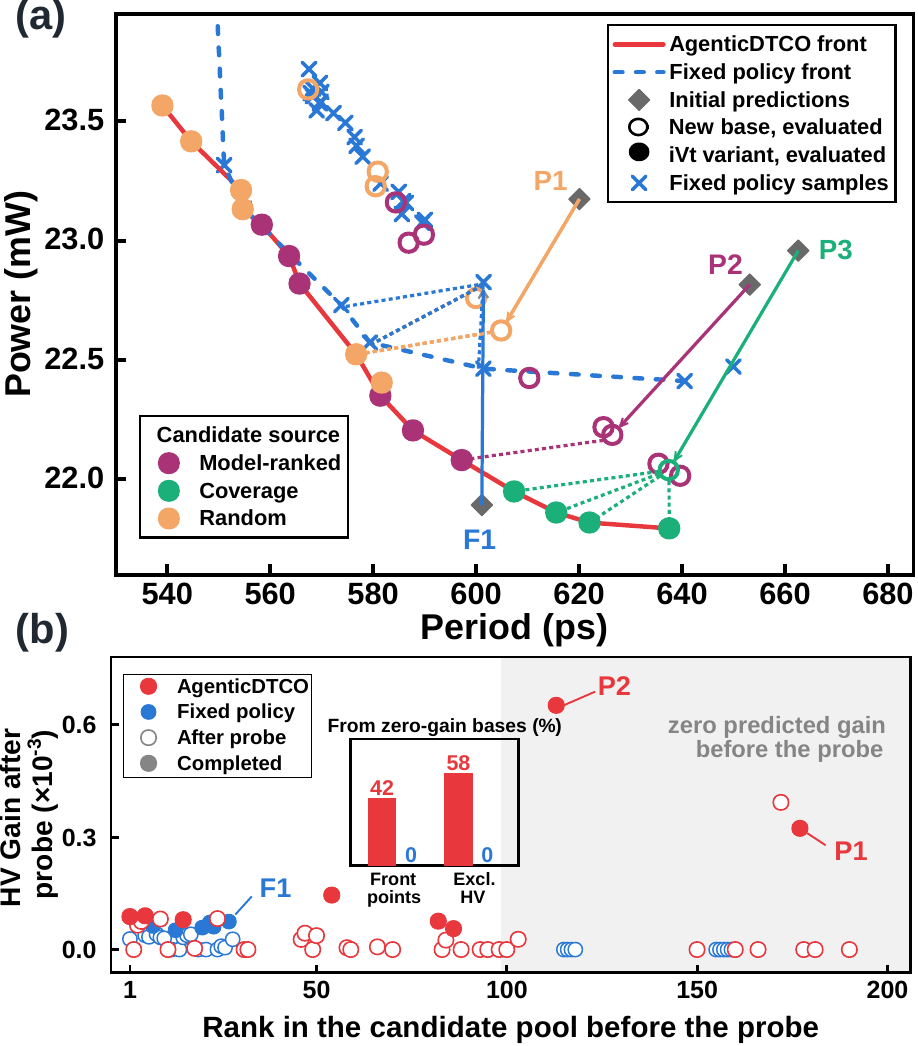}
\caption{Origin of the final Pareto front in one 30-evaluation joint-search run. (a) Arrows lead from initial predictions to measurements, and dotted lines join bases to their iVt variants. (b) Candidates probed in round~1. Inset: shares of final-front points and of exclusive HV from zero-gain bases, over three seeds. Exclusive HV is the HV lost when a front point is removed.}
\label{fig:front}
\end{figure}
\begin{table}[t]
\caption{Decisions behind the bases P1--P3 and F1}
\label{tab:5}
\centering
\footnotesize
\setlength{\tabcolsep}{3pt}
\renewcommand{\arraystretch}{1.2}
\newcommand{\tblrule}[1]{\noalign{\hrule height #1}}
\ifdefined\tIIIa\else\newlength{\tIIIa}\newlength{\tIIIb}\newlength{\tIIIc}\fi
\settowidth{\tIIIa}{\textbf{Base}}\settowidth{\tIIIb}{coverage}
\setlength{\tIIIc}{\dimexpr\linewidth-\tIIIa-\tIIIb-4\tabcolsep\relax}
\begin{tabular}{@{}c c >{\raggedright\arraybackslash}m{\tIIIc}@{}}
\tblrule{0.8pt}
\textbf{Base} & \textbf{Source} & \multicolumn{1}{c}{\textbf{Controller: diagnosis \boldmath$\rightarrow$ response}} \\
\tblrule{0.6pt}
\textbf{P1} & random & \textit{Cluster avoidance.} Top-ranked candidates crowd around \texttt{tfin}~7.2, \texttt{lg}~17~nm $\rightarrow$ keeps two random picks with thinner fins and longer gates and drops ranked points whose probed power is out of bounds \\
\hline
\textbf{P2} & {\renewcommand{\arraystretch}{1}\begin{tabular}[c]{@{}c@{}}model-\\ranked\end{tabular}} & \textit{Model check at the front.} Model untested at the ends of the front $\rightarrow$ adds neighbors of the six front bases and keeps the low-power one, P2, after the probe \\
\hline
\textbf{P3} & coverage & \textit{No early rejection.} All four round-1 bases, ranked 82 to 177, reached the front $\rightarrow$ holds low-ranked candidates such as P3 at rank 159 until the probe \\
\tblrule{0.6pt}
\textbf{F1} & {\renewcommand{\arraystretch}{1}\begin{tabular}[c]{@{}c@{}}model-\\ranked\end{tabular}} & \textit{Rank following.} No diagnosis $\rightarrow$ takes candidates by rank, here F1 at rank 27, inside the region P1 avoids \\
\tblrule{0.8pt}
\end{tabular}
\par\smallskip
\end{table}

\subsection{Effect of Partial Cell Characterization}\label{sec:ablation}
Partial measurements of probe cells remove most of the system prediction error before a library is completed. As shown in Fig.~\ref{fig:mech}(a) and (b), for candidates that complete system evaluation, characterizing two probe cells reduces the power MAPE from 1.60\% to 0.15\% and the period MAPE from 1.14\% to 0.17\% over the first five rounds, which correspond to the 30-evaluation budget. Over all 15 rounds, the power and period MAPEs fall from 0.83\% and 0.72\% to 0.11\% and 0.14\%, against 0.04\% and 0.12\% after library completion. The prediction accuracy after partial characterization is therefore already close to that after library completion.

The updated predictions also change which libraries are completed. In the first round of the fixed-policy run in Fig.~\ref{fig:mech}(c), seven of the eight candidates selected for completion after probing ranked outside the top eight before probing. Completing the eight libraries with the highest initial predicted HV gain without probes would have kept only one of these eight. Fig.~\ref{fig:mech}(d) shows that, at 90 technology-only evaluations, probing increases HV by 7.4\% for AgenticDTCO and by 8.7\% for the fixed policy over their runs without probes.

\subsection{Effect of In-Loop iVt Assignment}\label{sec:ivtabl}
In-loop iVt raises the hypervolume of the joint search. As shown in Fig.~\ref{fig:main}(b), with the same Surrogate DE engine and budget, in-loop iVt yields a 12.6\% higher mean HV than the sequential flow at 90 evaluations. Under the tighter 30-evaluation budget, the fixed policy with two variants per round does not exceed the sequential flow in the joint search. If the sequential flow gives 12 of its 30 evaluations to variants, its HV instead drops from 6.918 to 6.479, because the remaining 18 evaluations yield a weaker default-$V_{\mathrm{t}}$ front. With the LLM controller, AgenticDTCO decides both candidate selection and evaluation allocation in every round, and its joint search exceeds the sequential flow by 28.2\% at 30 evaluations and by 27.5\% at 90.

\begin{figure}[t]
\centering
\includegraphics[width=0.95\linewidth]{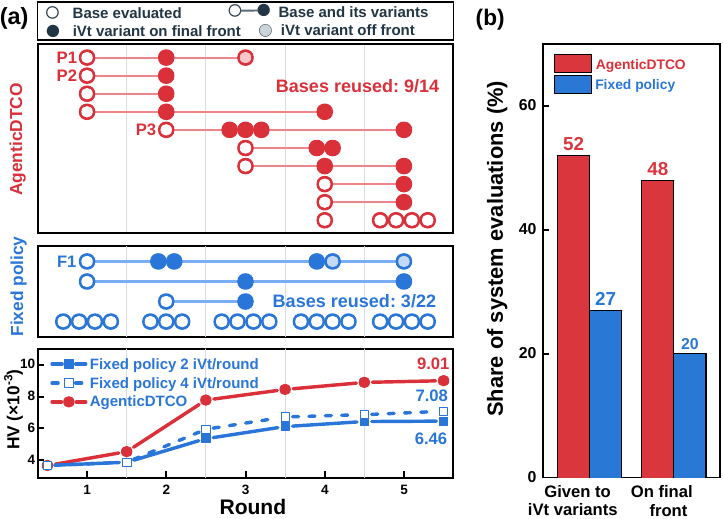}
\caption{Allocation of system evaluations to new bases and iVt variants. (a) Evaluations and HV by round in the run of Fig.~\ref{fig:front}. (b) Shares of evaluations given to iVt variants and ending on the final front, over three seeds.}
\label{fig:lineage}
\end{figure}

\subsection{Effect of the LLM Controller}\label{sec:how}
The controller can also analyze and select candidates whose initial predicted HV gain is zero. Fig.~\ref{fig:front} shows example bases selected by AgenticDTCO and the fixed policy in one 30-evaluation run, together with the Pareto fronts, and Table~\ref{tab:5} lists the diagnosis and response behind bases P1--P3 of the controller and F1 of the fixed policy. Fig.~\ref{fig:front}(b) shows that both methods probed candidates with zero initial predicted gain in round~1. P1 and P2, selected by the controller, gained after probing and were then completed. The zero-gain candidates probed by the fixed policy stayed near zero after probing, so it completed only libraries with positive initial predicted gain. All four bases evaluated by AgenticDTCO reached the round-1 Pareto front, and the controller therefore retained the low-ranked P3 for probing and system evaluation in round~2. Fig.~\ref{fig:front}(a) shows that the four iVt variants of P3 account for every final-front point below 22~mW. The inset of Fig.~\ref{fig:front}(b) shows that, across three seeds, zero-gain bases account for 42\% of AgenticDTCO's final-front points and 58\% of its exclusive HV, whereas both shares are zero for the fixed policy. The fixed policy takes a preset number of candidates from each source for probing, whereas the LLM controller of AgenticDTCO selects promising candidate combinations according to the current search state.

The controller also spreads iVt variants over more bases, and a larger share of its evaluations ends on the final front. Fig.~\ref{fig:lineage}(a) shows that, in the same run, AgenticDTCO built iVt variants on nine of the 14 bases it evaluated, whereas the fixed policy built on three of 22. In round~2, AgenticDTCO used one evaluation for P3 and four for one iVt variant of each round-1 base, whereas both variants evaluated by the fixed policy came from F1. Fig.~\ref{fig:lineage}(b) shows that, across three seeds, AgenticDTCO allocated 52\% of its system evaluations to iVt variants and the fixed policy 27\%. Designs remaining on the final front accounted for 48\% and 20\% of all system evaluations, respectively. A larger variant quota alone does not close this gap. In one run with four variants per round, the fixed policy gave 67\% of its evaluations to variants, more than the controller's 52\%, yet closed only about one quarter of the final HV gap. Besides the number of variants, the choice of bases therefore also affects the search gain. The LLM controller decides from the measured system results of the previous round on which bases to generate variants in the next round.

\ifdefined\tblbox\else\newsavebox{\tblbox}\fi
\begin{table}[t]
\caption{Constrained design intents at 30 system evaluations}
\label{tab:3}
\centering
\footnotesize
\setlength{\tabcolsep}{2.2pt}
\renewcommand{\arraystretch}{1.2}
\newcommand{\tblrule}[1]{\noalign{\hrule height #1}}
\newcommand{\tblstack}[1]{{\renewcommand{\arraystretch}{1}%
\begin{tabular}[c]{@{}c@{}}\rule{0pt}{1.2\ht\strutbox}#1\rule[-1.2\dp\strutbox]{0pt}{0pt}\end{tabular}}}
\newcommand{\tblhead}[1]{{\bfseries\boldmath\tblstack{#1}}}
\begin{lrbox}{\tblbox}%
\begin{tabular}{@{}ccccc@{}}
\tblrule{0.8pt}
\tblhead{Design Intent} & \tblhead{Method} & \tblhead{Nominal} & \tblhead{Final\\value\,$\downarrow$} & \tblhead{Change vs.\\Nominal} \\
\tblrule{0.6pt}
Minimize period (ps) & \textbf{AgenticDTCO} & \multirow{2}{*}{646.3} & \textbf{613.6} & \textbf{\boldmath $-$5.1\%} \\
$P \leq 22$ mW & Fixed policy & & 668.9 & $+$3.5\% \\
\hline
Minimize power (mW) & \textbf{AgenticDTCO} & \multirow{2}{*}{23.707} & \textbf{23.346} & \textbf{\boldmath $-$1.5\%} \\
$T \leq 550$ ps & Fixed policy & & 23.394 & $-$1.3\% \\
\hline
Minimize PDP (pJ) & \textbf{AgenticDTCO} & \multirow{2}{*}{15.323} & \textbf{13.038} & \textbf{\boldmath $-$14.9\%} \\
$P \leq 22.4$ mW, $T \leq 590$ ps & Fixed policy & & Infeasible & --- \\
\tblrule{0.8pt}
\end{tabular}%
\end{lrbox}%
\ifdim\wd\tblbox>\linewidth
\resizebox{\linewidth}{!}{\usebox{\tblbox}}%
\else
\usebox{\tblbox}%
\fi
\end{table}

\ifdefined\tblbox\else\newsavebox{\tblbox}\fi
\begin{table}[t]
\caption{Hypervolume and cost with three LLM controllers}
\label{tab:4}
\centering
\footnotesize
\setlength{\tabcolsep}{3.4pt}
\renewcommand{\arraystretch}{1.2}
\newcommand{\tblrule}[1]{\noalign{\hrule height #1}}
\newcommand{\tblstack}[1]{{\renewcommand{\arraystretch}{1}%
\begin{tabular}[c]{@{}c@{}}\rule{0pt}{1.2\ht\strutbox}#1\rule[-1.2\dp\strutbox]{0pt}{0pt}\end{tabular}}}
\newcommand{\tblhead}[1]{{\bfseries\boldmath\tblstack{#1}}}
\begin{lrbox}{\tblbox}%
\begin{tabular}{@{}cccccc@{}}
\tblrule{0.8pt}
\tblhead{LLM} & \tblhead{Tokens\\(in / out)} & \tblhead{LLM\\time (h)} & \tblhead{Cost (\$)} &
\tblhead{HV\\($\times 10^{-3}$)} & \tblhead{Gain\\vs. fixed} \\
\tblrule{0.6pt}
gpt-6.1-sol & 1.85M / 31.8k & 0.34 & 2.14 & \textbf{8.866} & \textbf{\boldmath $+$31.3\%} \\
gpt-6.1-terra & 0.93M / 11.3k & 0.10 & 0.67 & 8.692 & $+$28.7\% \\
gpt-6-luna & 1.22M / 43.3k & 0.12 & 0.12 & 8.427 & $+$24.8\% \\
Fixed policy & -- & -- & -- & 6.755 & --- \\
\tblrule{0.8pt}
\end{tabular}%
\end{lrbox}%
\ifdim\wd\tblbox>\linewidth
\resizebox{\linewidth}{!}{\usebox{\tblbox}}%
\else
\usebox{\tblbox}%
\fi
\end{table}

\subsection{Additional Design Intents and LLMs}\label{sec:general}
AgenticDTCO also supports changing the optimization objective in natural language. A design intent is given as one sentence, and the controller converts it in round~1 into a structured objective with constraints, whereas the fixed policy directly receives the same structured objective. Averaged over three runs, AgenticDTCO reaches a better final period, power, or power--delay product (PDP) under each of the three intents (Table IV). Under the dual constraints of a 22.4-mW power cap and a 590-ps period cap, AgenticDTCO finds feasible designs in every run, with a PDP 14.9\% below that of the nominal design, whereas the fixed policy finds no feasible design.

To examine whether the gain holds with other LLMs, we test three LLMs in the same joint search with a budget of 30 system evaluations. As shown in Table~\ref{tab:4}, all three outperform the fixed policy. The least expensive, \texttt{gpt-6-luna}, improves mean HV by 24.8\% over the fixed policy, retaining 79\% of the gain achieved by \texttt{gpt-6.1-sol} while reducing the LLM cost from \$2.14 to \$0.12 per run.

\section{Conclusion}\label{sec:conclusion}
AgenticDTCO formulates DTCO as a search under two budgets, in which an LLM controller selects candidates and reallocates cell characterizations and system evaluations in every round. It combines partial cell characterization, which corrects a candidate's library and system predictions with two probe cells before library completion, with in-loop iVt assignment, which adds variants of evaluated designs as low-cost candidates and lets their measured results guide the technology search. On an ASAP7 $8\times8$ systolic MAC array, AgenticDTCO with 30 system evaluations nearly matches the hypervolume that a fixed policy reaches with 90, and its advantage is largest under the tighter budget. Future work will extend AgenticDTCO to more designs and technology nodes and test other search policies in the same loop.

\clearpage
\bibliographystyle{IEEEtran}
\bibliography{refs}

\end{document}